\pdfoutput=1
\documentclass[sigconf,nonacm]{acmart}

\usepackage{booktabs}
\usepackage{multirow}
\usepackage{colortbl}
\usepackage{subcaption}
\usepackage{enumitem}
\usepackage{fontawesome5}

\newcommand{\mymodel}{\textsc{RecScale}}
\newcommand{\codeurl}{https://github.com/KevinC2015/RecScale}

\begin{document}

\title{RecScale: Stack Less, Loop More for Parameter-Efficient Scaling in Sequential Recommendation}

\author{Yuqing Liu\textsuperscript{1}\quad Huiyuan Chen\textsuperscript{2\,\dag}\quad Jingru Cheng\textsuperscript{3}\quad Geo Zhang\textsuperscript{3}\quad Philip S. Yu\textsuperscript{1}}
\affiliation{%
  \institution{\textsuperscript{1}University of Illinois Chicago\quad \textsuperscript{2}Amazon\quad \textsuperscript{3}Stanford University\\
  \{yliu363, psyu\}@uic.edu\quad huiyuach@amazon.com \quad \{cjr63, gmzhang\}@stanford.edu}
  \country{}}

\renewcommand{\shortauthors}{Liu et al.}

\begin{abstract}
Scaling sequential recommenders through deeper stacks increases computational depth and parameter count together, raising the question of how much independent parameterization is needed to preserve recommendation performance.
We introduce \mymodel{}, a framework that combines recursive parameter sharing with depth-specific low-rank specialization, decoupling computational depth from the number of independent encoder blocks.
We instantiate \mymodel{} on attention-based HSTU and state-space Mamba-2 encoders, jointly training shared weights and adapters from scratch.
Experiments on four Amazon datasets show that, at a matched effective depth of 16, sharing two blocks across eight loop iterations reduces encoder parameters by approximately 87.5\%, with average relative performance losses of approximately 3--4\%.
Adding depth-specific specialization narrows HSTU's average NDCG@10 loss to 0.94\% and yields a 1.50\% gain for Mamba-2, while retaining encoder parameter reductions of at least 57.7\% and 59.0\%, respectively.
Further analyses characterize how shared block count, adapter rank, computational depth, and loop strategy shape this trade-off.
These findings show that \emph{stacking less} and \emph{looping more} offers a parameter-efficient alternative to independent depth expansion.
Our code is available at  \href{\codeurl}{\textcolor{blue!60!black}{\faGithub\ \texttt{\codeurl}}}.
\end{abstract}


\maketitle

\begingroup
\renewcommand\thefootnote{\dag}%
\footnotetext{Work done prior to joining Amazon.}%
\endgroup

\section{Introduction}

Sequential recommendation predicts a user's next interaction from their historical behavior sequence~\cite{wang2022sequential}.
Following advances in scaling language models~\cite{kaplan2020scaling}, recent work has explored increasing the capacity of sequential recommendation models~\cite{hstu,zivic2024scaling,mtgr}. One straightforward approach is to increase encoder depth by stacking more independently parameterized layers.
However, recommender systems often operate with sparse interaction data and limited user histories~\cite{sasrec,zhang2024scaling,ardalani2022understanding,guo2023embedding,chen2022denoising}, raising questions about how effectively additional parameters can be learned and used. This motivates us to revisit depth expansion in sequential recommendation: is stacking more independent layers a parameter-efficient way to improve recommendation performance?

Answering this question requires distinguishing computational depth from independent parameterization. Computational depth determines how many successive transformations are applied to sequence representations, whereas independent parameterization determines whether these transformations use distinct or shared weights.
Conventional stacking increases computational depth and the number of independent parameters simultaneously, making it difficult to disentangle their respective contributions.
Recursive parameter sharing separates these two factors by reusing a smaller set of encoder blocks~\cite{universaltransformer,takase2023lessons,giannou2023looped,fan2025looped,zhu2025scaling}.
We define effective depth as the total number of block applications. For example, applying four shared blocks four times yields an effective depth of sixteen, matching a sixteen-layer stack while storing only four sets of block parameters.
However, strict parameter sharing requires the same encoder block to serve multiple computational depths, limiting its ability to learn depth-dependent transformations.
In language modeling, Relaxed Recursive Transformers (RRT)~\cite{bae2025relaxed}
and Mixture-of-Recursions (MoR)~\cite{bae2026mixture} relax this constraint by supplementing shared transformations with depth-specific adaptations.

Recently, recursive refinement has also attracted growing attention in recommender systems, with studies exploring latent reasoning and representation refinement~\cite{liu2025lares,tang2026think}, as well as recursive modeling of latent interests and user preference states~\cite{deng2026recrec,shaik2026recrec}.
Further efforts investigate process-supervised loop computation for click-through rate prediction~\cite{loopctr} and item-level adaptive recursion for sequential recommendation~\cite{looprec}.
These works demonstrate the potential of recursive computation for improving recommendation performance through dedicated architectures and learning strategies. In a complementary direction, we examine the trade-off arising from parameter sharing itself: \emph{at a fixed effective depth, to what extent can shared computation replace independently parameterized layers while preserving recommendation performance?}

To investigate this question, we introduce \mymodel, a framework for parameter-efficient depth scaling in sequential recommenders. \mymodel\ organizes encoder computation through two configurable factors: the number of independent blocks and the number of loop iterations.
We consider two loop strategies~\cite{bae2026mixture,zhu2025scaling}: (1) model-loop, where each loop iteration applies all shared blocks in sequence, and (2) layer-loop, where each block is applied for multiple consecutive iterations before proceeding to the next.
Furthermore, each shared block is equipped with distinct LoRA adapters at every loop iteration, allowing each block to specialize at different computational depths.
Rather than adapting pretrained weights as in standard LLM fine-tuning paradigms~\cite{hu2022lora}, we jointly train both the shared parameters and the LoRA adapters from scratch with a sampled-softmax objective for next-item prediction.
To assess the applicability of \mymodel\ across backbone architectures, we apply it to the attention-based HSTU~\cite{hstu} and Mamba-2~\cite{mamba2}, a selective state space model (SSM).

Experiments on four Amazon datasets show that, at matched effective depths, shared computation can replace a substantial proportion of independently parameterized layers while largely preserving recommendation performance.
For instance, two shared blocks looped eight times reduce encoder parameters by 87.5\% relative to a sixteen-layer stack, with average relative performance losses of up to 4\% in NDCG@10 and HR@10 for both backbones.
Adding depth-specific adaptation to the same structure narrows these losses to about 1\% for HSTU and yields slight average improvements for Mamba-2, while retaining encoder parameter reductions of at least 57.7\% and 59.0\% across all adapter ranks, respectively.
These results suggest that \textbf{\emph{stacking less, looping more}} can offer a favorable trade-off between encoder parameter footprint and recommendation performance, especially when combined with depth-specific specialization.
Our main contributions are summarized as follows:
\begin{itemize}[leftmargin=*]
    \item We present \mymodel, a recursive framework for sequential recommendation that combines parameter sharing with depth-specific low-rank specialization, instantiated on both attention-based and SSM-based encoders trained from scratch.
    \item We compare shared and stacked encoders at matched effective depths to disentangle computational depth from independent parameterization, and systematically analyze the effects of block count, loop iterations, loop strategies, and adapter rank.
    \item We characterize how backbone architecture and depth-specific specialization shape the parameter--performance trade-off, showing that low-rank adaptation can mitigate performance losses from strict sharing.
\end{itemize}

\section{Related Work}

\subsection{Sequential Recommendation}
Sequential recommendation aims to predict users' future preferences by modeling their historical interactions.
Existing methods adopt various neural architectures, including recurrent and convolutional networks~\cite{gru4rec,caser,wu2019session} and Transformer-based models~\cite{sasrec,bert4rec}, to capture sequential dependencies.
More recently, advances in scalable recommendation have driven the development of architectures tailored to industrial recommender systems~\cite{wukong,onetrans,mixformer}.
HSTU~\cite{hstu} reformulates recommendation as a sequential transduction task and introduces pointwise aggregated attention to better capture user preference intensity, while employing gated feature transformations for efficient sequence modeling. Building upon HSTU, MTGR~\cite{mtgr} incorporates heterogeneous features and leverages user-level compression to improve scalability.
In parallel, selective state space models~\cite{mamba,mamba2} have been explored as efficient alternatives to attention-based architectures for sequential recommendation~\cite{mamba4rec,yang2024uncovering,fan2025tim4rec}.
Despite these advances, these architectures commonly scale model capacity by stacking independently parameterized blocks, each contributing to a larger dense encoder parameter footprint and higher memory costs. This motivates us to investigate whether recursive parameter sharing can reduce the number of encoder parameters while maintaining the same computational depth and competitive recommendation performance.

\subsection{Recursive Models}
Recursive computation offers a parameter-efficient alternative to conventional layer stacking by reusing model parameters across network depth.
Universal Transformer~\cite{universaltransformer} pioneered recurrence over depth in Transformers, enabling iterative refinement of hidden representations.
Subsequent studies explored cross-layer parameter sharing for model compression~\cite{albert} and introduced architectural adaptations to improve representational flexibility~\cite{gowider,edgeformer}.
Recent advances in looped Transformers~\cite{yang2024looped,bae2025relaxed,he2026looping} have focused on enhancing model expressiveness and supporting deeper recurrent computation.
Inspired by these developments, LARES~\cite{liu2025lares} employs depth-recurrent latent reasoning to enhance sequential recommendation through self-supervised pretraining and reinforcement post-training.
LoopCTR~\cite{loopctr} develops a recursive architecture with hyper-connected residuals and MoE for click-through rate prediction, adopting multi-depth supervision to support zero-loop inference.
Other approaches~\cite{deng2026recrec,shaik2026recrec} investigate recursive refinement of user representations through latent interest reasoning and evidence-anchored state updates, while LoopRec~\cite{looprec} introduces item-level adaptive recursion to allocate computation across historical interactions.
Unlike prior recursive recommenders that develop specialized architectures to improve recommendation performance or optimize computation allocation, our work characterizes the parameter--performance trade-off of recursive parameter sharing in established sequential recommender architectures.

\section{Preliminaries}

\subsection{Problem Formulation}
Let $\mathcal{V}$ denote the item set. For a user, let $\mathcal{S} = (v_1, v_2, \ldots, v_n)$ denote the chronologically ordered interaction sequence. Given $\mathcal{S}$, the goal is to predict the next item $v_{n+1} \in \mathcal{V}$.
Each interaction additionally carries a timestamp, which is used only by the relative attention bias of HSTU (Section~\ref{sec:backbone-impl}).

\subsection{Backbone Encoders}
\label{sec:encoder}
A learnable embedding matrix
$\mathbf{E} \in \mathbb{R}^{|\mathcal{V}| \times d}$
maps each item $v$ to a $d$-dimensional vector $\mathbf{e}_v$, and learnable positional embeddings $\mathbf{P} \in \mathbb{R}^{n \times d}$ encode the order of interactions. The encoder input is
\begin{equation}
\label{eq:encoder-input}
\mathbf{H}^{(0)} = [\mathbf{e}_{v_1}, \ldots, \mathbf{e}_{v_n}]^{\top}
  + \mathbf{P}.
\end{equation}

A conventional encoder refines this input with a stack of $D$ independently parameterized blocks:
\begin{equation}
\label{eq:stacked-encoder}
\mathbf{H}^{(\ell)}
=
f_{\theta_\ell}\bigl(\mathbf{H}^{(\ell-1)}\bigr),
\qquad \ell=1,\ldots,D,
\end{equation}
where each block preserves the representation shape $\mathbb{R}^{n \times d}$. The representation at the last position is used to score candidate items.
We consider HSTU and Mamba-2 as two backbones that differ in sequence-mixing mechanisms but share a common block template:
\begin{equation}\label{eq:block-template}
f_{\theta}(\mathbf{H}) = \mathbf{H}
  + \Phi\bigl(\mathrm{Norm}(\mathbf{H})\,\mathbf{W}_{\mathrm{in}}\bigr)
    \,\mathbf{W}_{\mathrm{out}},
\end{equation}
where $\mathbf{W}_{\mathrm{in}}$ is the fused input projection,
$\mathbf{W}_{\mathrm{out}}$ is the output projection, and
$\Phi(\cdot)$ is a causal sequence-mixing module with
internal normalization and gating.
The block parameters $\theta$ comprise $\mathbf{W}_{\mathrm{in}}$, $\mathbf{W}_{\mathrm{out}}$, and the parameters of $\mathrm{Norm}$ and $\Phi$.
The two backbones instantiate this template differently (Section~\ref{sec:backbone-impl}).
\emph{HSTU}~\cite{hstu} adopts pointwise attention with a relative attention bias and has been scaled to industrial generative recommendation.
\emph{Mamba-2}~\cite{mamba2} adopts a selective state space model with linear cost in sequence length and has proven effective for sequential recommendation~\cite{mamba4rec, zhang2025ssd4rec}.

Our method exploits two properties of this template.
First, shape-preserving blocks support repeated computation under different loop strategies.
Second, the input and output projections provide common locations for depth-specific low-rank specialization.
Since neither requires changing the internal architecture of $\Phi$, the method is agnostic to the backbone.

\section{The Proposed \mymodel}
\begin{figure*}[t]
\centering
\includegraphics[width=\textwidth]{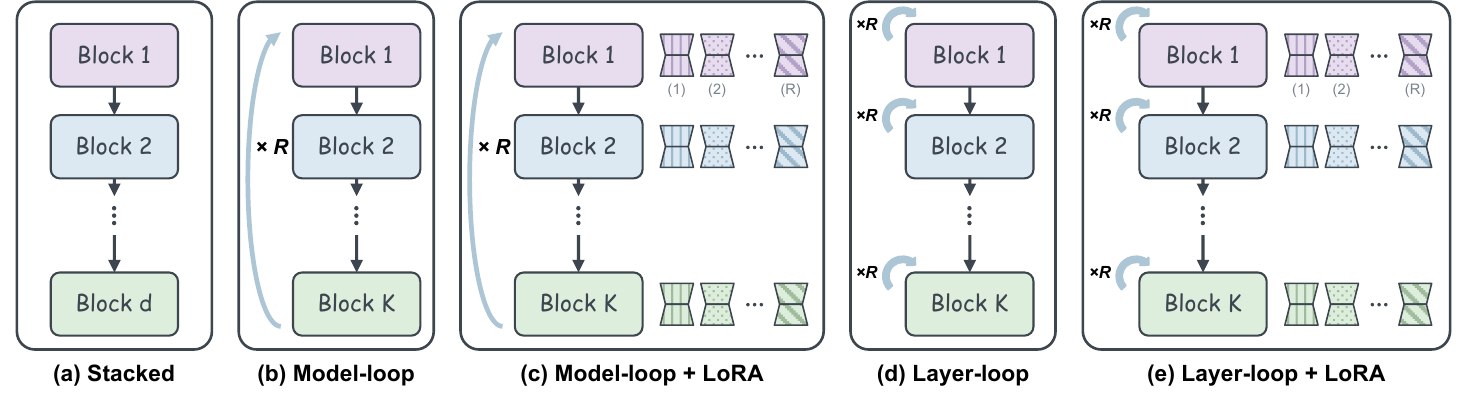}
\caption{Overview of \mymodel.
(a) A conventional stacked encoder with $D$ independently parameterized blocks.
(b) Model-loop and (d) layer-loop reuse $K$ shared blocks over $R$ loop iterations, differing only in the order of block applications.
(c) and (e) add depth-specific LoRA adapters to each block application. All loop variants have an effective depth of $D_{\mathrm{eff}}=KR$ and store $K$ sets of shared block parameters, with additional depth-specific adapter parameters in the LoRA variants.}
\label{fig:framework}
\end{figure*}

As illustrated in Figure~\ref{fig:framework}, \mymodel{} builds on the block template in Section~\ref{sec:encoder} through recursive parameter sharing with two loop strategies (Section~\ref{sec:recursive-depth}) and depth-specific low-rank specialization (Section~\ref{sec:loop-lora}). We instantiate these components on HSTU and Mamba-2 (Section~\ref{sec:backbone-impl}) and jointly train the shared weights and adapters from scratch for next-item prediction (Section~\ref{sec:training}).

\subsection{Recursive Parameter Sharing}
\label{sec:recursive-depth}
To decouple computational depth from independent parameterization, we construct a loop encoder that reuses shared blocks according to a computation schedule. \\

\noindent\textbf{Shared blocks and schedule.}
The loop encoder contains $K$ independently parameterized blocks of the form in Eq.~\eqref{eq:block-template}, with parameters $\theta_1,\ldots,\theta_K$.
A schedule $\pi=(\pi_1,\ldots,\pi_{D_{\mathrm{eff}}})$, where $\pi_\ell \in \{1,\ldots,K\}$, specifies the block applied at each computational depth:
\begin{equation}
\label{eq:loop-encoder}
\mathbf{H}^{(\ell)}
=
f_{\theta_{\pi_\ell}}
\bigl(\mathbf{H}^{(\ell-1)}\bigr),
\qquad \ell=1,\ldots,D_{\mathrm{eff}},
\end{equation}
starting from $\mathbf{H}^{(0)}$ in Eq.~\eqref{eq:encoder-input}.
Unlike Eq.~\eqref{eq:stacked-encoder}, which uses distinct parameters $\theta_\ell$ at each depth, $\theta_{\pi_\ell}$ selects the parameters of the block specified by the schedule, allowing multiple depths to share the same block parameters.
Each block is applied $R$ times, yielding
\begin{equation}
\label{eq:effective-depth}
D_{\mathrm{eff}}=KR.
\end{equation}
At the same effective depth, recursive sharing reduces the block parameter count by a factor of $R$.
During training, gradients from all applications of each block jointly update its shared parameters. \\

\noindent\textbf{Loop strategies.}
The order of shared transformations may affect how representations evolve across computational depths.
We therefore consider two loop strategies: (1) \emph{model-loop}, which applies all $K$ blocks in sequence in each loop iteration; and (2) \emph{layer-loop}, which applies each block $R$ consecutive times before proceeding to the next. The corresponding schedules $\pi$ are:
\begin{equation}
\label{eq:loop-orders}
\begin{aligned}
\text{Model-loop:}\quad
  &(\underbrace{1, 2, \ldots, K}_{\text{iteration } 1}, \;\ldots,\;
    \underbrace{1, 2, \ldots, K}_{\text{iteration } R}), \\
\text{Layer-loop:}\quad
  &(\underbrace{1, \ldots, 1}_{R \text{ times}},\,
    \underbrace{2, \ldots, 2}_{R \text{ times}}, \;\ldots,\;
    \underbrace{K, \ldots, K}_{R \text{ times}}).
\end{aligned}
\end{equation}
Both strategies use the same parameter count and effective depth, isolating the effect of block application order.
When $K=1$, both strategies repeatedly apply a single block and are therefore equivalent. When $R=1$, each of the $K$ independent blocks is applied once, and the encoder reduces to conventional stacking in Eq.~\eqref{eq:stacked-encoder}.

\subsection{Depth-Specific Low-Rank Specialization}
\label{sec:loop-lora}
Recursive sharing ties each block's parameters across computational depths, restricting its ability to learn depth-dependent transformations.
For example, early iterations may aggregate coarse user interests, while later iterations refine these representations for next-item prediction.
Inspired by RRT~\cite{bae2025relaxed}, we relax this constraint by introducing depth-specific low-rank adapters~\cite{hu2022lora}. \\

\noindent\textbf{Independent adapters across depths.}
Since low-rank updates are effective on the linear projections of both Transformers~\cite{hu2022lora} and state space models~\cite{galim2024parameter},
we apply adapters only to the input and output projections in both backbones.
For each block $k\in\{1,\ldots,K\}$, let $\mathbf{W}_k \in \{\mathbf{W}_{\mathrm{in},k},\mathbf{W}_{\mathrm{out},k}\}$ denote either projection defined in Eq.~\eqref{eq:block-template}.
At loop iteration $m\in\{1,\ldots,R\}$, its effective weight is
\begin{equation}
\label{eq:loop-lora}
\mathbf{W}_{k,m}
=
\mathbf{W}_k
+
 \mathbf{W}^{\downarrow}_{k,m}\mathbf{W}^{\uparrow}_{k,m},
\end{equation}
where
$\mathbf{W}^{\downarrow}_{k,m} \in \mathbb{R}^{d_{\mathrm{in}}\times r}$
and
$\mathbf{W}^{\uparrow}_{k,m} \in \mathbb{R}^{r\times d_{\mathrm{out}}}$
form an update of rank at most $r$ to
$\mathbf{W}_k\in
\mathbb{R}^{d_{\mathrm{in}}\times d_{\mathrm{out}}}$.
We omit the superscripts distinguishing the two projections for clarity.
Here, $m$ indexes the applications of block $k$, and the corresponding computational depth in Eq.~\eqref{eq:loop-encoder} is $\ell = (m-1)K + k$ under model-loop and $\ell = (k-1)R + m$ under layer-loop.
The base weight $\mathbf{W}_k$ is shared across iterations, whereas the adapter factors are independent across blocks, iterations, and projections.
All remaining parameters of each block are fully shared across loop iterations.
Thus, the encoder contains $KR$ distinct adapters for each projection type.
For example, $K=4$ and $R=4$ yield sixteen input-projection adapters and sixteen output-projection adapters.
We initialize $\mathbf{W}^{\downarrow}_{k,m}$ with Kaiming initialization~\cite{he2015delving} and $\mathbf{W}^{\uparrow}_{k,m}$ to zero, so that each low-rank update is initially zero.\\

\noindent\textbf{Parameter overhead.}
We focus on encoder parameters, excluding the item embedding table and the positional embeddings, which are unchanged by recursive sharing.
A rank-$r$ adapter for a projection of size $d_{\mathrm{in}}\times d_{\mathrm{out}}$ introduces $r(d_{\mathrm{in}}+d_{\mathrm{out}})$ parameters.
Therefore, adapting both input and output projections incurs an overhead of $rS_{\mathrm{proj}}$ per block application, where
\begin{equation}
S_{\mathrm{proj}} =
\sum_{p\in\{\mathrm{in},\mathrm{out}\}}
\left(d_{\mathrm{in}}^{(p)}+d_{\mathrm{out}}^{(p)}\right),
\end{equation}
and $d_{\mathrm{in}}^{(p)}$ and
$d_{\mathrm{out}}^{(p)}$ denote the dimensions of projection $p$.
With independent adapters across all $KR$ block applications, the total parameter count of the recursive blocks can be represented as
\begin{equation}
\label{eq:lora-params}
P_{\mathrm{recursive}}
=
K P_{\mathrm{block}} + KRrS_{\mathrm{proj}},
\end{equation}
where $P_{\mathrm{block}}$ is the parameter count of one block without adapters.
The first term stores the shared block parameters, while the second allocates depth-specific capacity.
An independently stacked encoder at the same effective depth contains
$P_{\mathrm{stack}}=KR P_{\mathrm{block}}$
block parameters, giving the ratio
\begin{equation}
\label{eq:parameter-ratio}
\frac{P_{\mathrm{recursive}}}{P_{\mathrm{stack}}}
=
\frac{1}{R}+\frac{rS_{\mathrm{proj}}}{P_{\mathrm{block}}}.
\end{equation}
At a fixed effective depth $D_{\mathrm{eff}}=KR$,
$K$ controls the shared capacity, whereas $r$ controls the adapter overhead and degree of specialization.
Setting $r=0$ recovers recursive sharing without LoRA.

\begin{figure}[t]
    \centering
    \begin{subfigure}[b]{0.48\columnwidth}
        \centering
        \includegraphics[height=4.5cm]
        {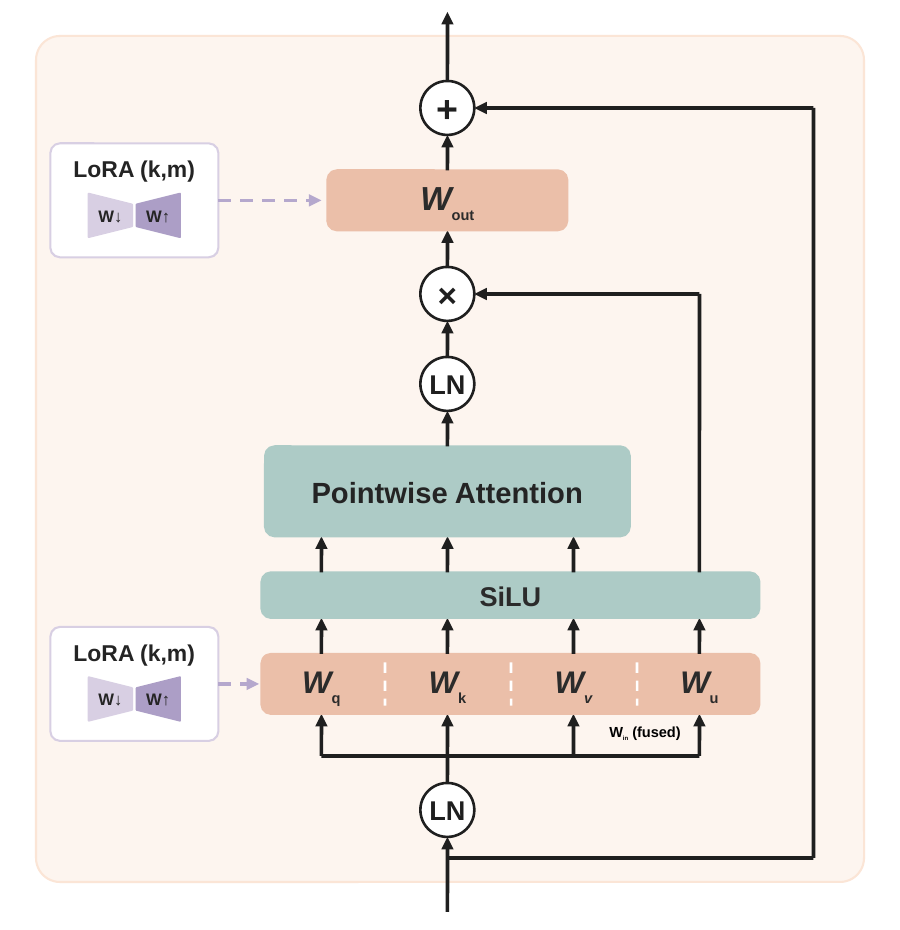}
        \caption{HSTU}
        \label{fig:hstu-block}
    \end{subfigure}
    \hfill
    \begin{subfigure}[b]{0.48\columnwidth}
        \centering
        \includegraphics[height=4.5cm]
        {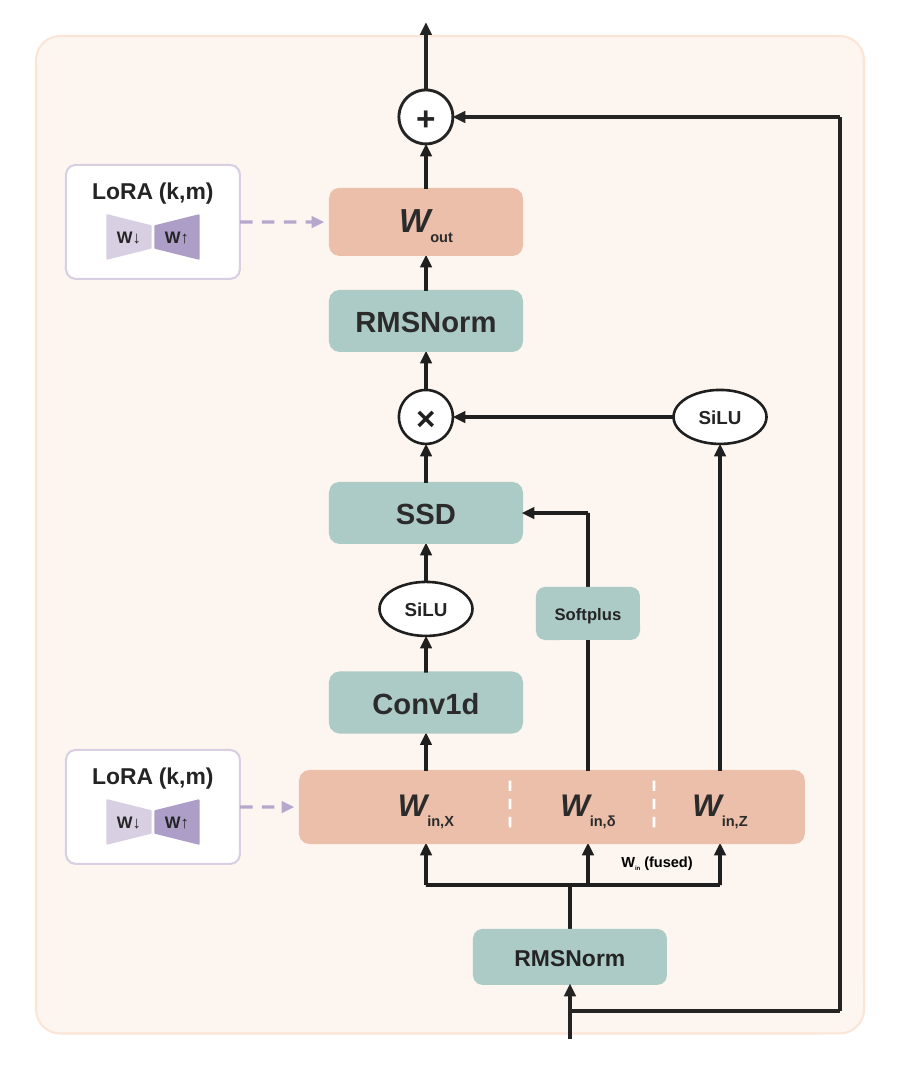}
        \caption{Mamba-2}
        \label{fig:mamba2-block}
    \end{subfigure}
    \caption{Depth-specific LoRA placement in HSTU and Mamba-2. Adapters augment the fused input and output projections, while the remaining block parameters are shared across loop iterations.}
    \label{fig:backbone-lora}
\end{figure}

\subsection{Backbone Instantiations}
\label{sec:backbone-impl}
We instantiate the block template in Eq.~\eqref{eq:block-template} with HSTU and Mamba-2.
Figure~\ref{fig:backbone-lora} illustrates the adapter placement in both backbone blocks.
For clarity, we omit head indices, dropout, attention weight scaling, and additive biases other than the relative attention bias.

\noindent\textbf{HSTU}~\cite{hstu} instantiates the block template with gated pointwise attention. Given input representations $\mathbf{H}$, its computation is
\begin{equation}
\label{eq:hstu-block}
\begin{aligned}
[\mathbf{Q},\mathbf{K},\mathbf{V},\mathbf{U}]
&= \mathrm{SiLU}\bigl(
   \mathrm{LayerNorm}(\mathbf{H})\mathbf{W}_{\mathrm{in}}
   \bigr),\\
\mathbf{A}
&= \bigl(
   \mathrm{SiLU}\bigl(
\mathbf{Q}\mathbf{K}^{\top}+\mathbf{B}_{\mathrm{rel}}
   \bigr)\odot\mathbf{M}
   \bigr)\mathbf{V},\\
f_{\theta}^{\mathrm{HSTU}}(\mathbf{H})
&= \mathbf{H}
   +\bigl(\mathrm{LayerNorm}(\mathbf{A})
\odot\mathbf{U}\bigr)\mathbf{W}_{\mathrm{out}}.
\end{aligned}
\end{equation}
Here, $\mathbf{Q}$, $\mathbf{K}$, and $\mathbf{V}$ denote queries, keys, and values, respectively, $\mathbf{U}$ is the gate, and $\mathbf{A}$ is the attention output.
$\mathbf{B}_{\mathrm{rel}}$ combines learnable biases over relative positions and time gaps between interactions, while $\mathbf{M}$ is the causal mask.
The activation, pointwise attention, normalization, and gating together instantiate $\Phi$ in Eq.~\eqref{eq:block-template}.

At each block application, the depth-specific update to $\mathbf{W}_{\mathrm{in}}$ jointly modifies the query, key, value, and gate representations, while the update to $\mathbf{W}_{\mathrm{out}}$ adapts the projection of the gated attention output. The relative attention bias is shared across iterations.\\

\noindent\textbf{Mamba-2}~\cite{mamba2} instantiates the block template with a selective state space model.
Given input representations $\mathbf{H}$, its computation is
\begin{equation}
\label{eq:mamba2-block}
\begin{aligned}
[\mathbf{Z},\mathbf{X}_{\mathrm{in}},\boldsymbol{\delta}]
&= \mathrm{RMSNorm}(\mathbf{H})\mathbf{W}_{\mathrm{in}},\\
[\mathbf{X},\mathbf{B},\mathbf{C}]
&= \mathrm{SiLU}\bigl(
   \mathrm{Conv1d}(\mathbf{X}_{\mathrm{in}})\bigr),\\
\mathbf{Y}
&= \mathrm{SSD}\bigl(
\mathbf{X},\mathbf{A}_{\mathrm{ssm}},
\mathbf{B},\mathbf{C},
\mathrm{softplus}(\boldsymbol{\delta})\bigr),\\
f_{\theta}^{\mathrm{Mamba}}(\mathbf{H})
&= \mathbf{H}
   +\mathrm{RMSNorm}\bigl(
   \mathbf{Y}\odot\mathrm{SiLU}(\mathbf{Z})\bigr)
   \mathbf{W}_{\mathrm{out}}.
\end{aligned}
\end{equation}
Here, $\mathbf{Z}$ is the gate, and
$\mathbf{X}_{\mathrm{in}}$ denotes the convolutional input.
The causal depthwise convolution and activation produce the SSM input $\mathbf{X}$ and the input-dependent state space factors $\mathbf{B}$ and $\mathbf{C}$.
$\mathbf{A}_{\mathrm{ssm}}$ contains the input-independent state-transition parameters, while $\mathrm{softplus}(\boldsymbol{\delta})$ provides positive step sizes.
$\mathrm{SSD}$ denotes the state space duality computation of Mamba-2, including a learned direct term from $\mathbf{X}$ to $\mathbf{Y}$.
The convolution, activation, state space mixing, normalization, and gating together instantiate $\Phi$ in Eq.~\eqref{eq:block-template}.

At each block application, the depth-specific update to $\mathbf{W}_{\mathrm{in}}$ jointly modifies the gate, the convolutional input, and the step sizes, while the update to $\mathbf{W}_{\mathrm{out}}$ adapts the projection of the gated state space output.
The convolution, state space, and normalization parameters remain shared across loop iterations.

\subsection{Training Objective}
\label{sec:training}
Let $\mathbf{h}_i$ denote the representation at position
$i$ in the encoder output $\mathbf{H}^{(D_{\mathrm{eff}})}$.
To predict the next item $v_{i+1}$, we score each candidate item $v$ via cosine similarity between $\mathbf{h}_i$ and its embedding $\mathbf{e}_v$:
\begin{equation}
\label{eq:score}
s(\mathbf{h}_i,v) = \frac{1}{\tau}\,
  \frac{\mathbf{h}_i^{\top}\mathbf{e}_v}
       {\lVert\mathbf{h}_i\rVert\,\lVert\mathbf{e}_v\rVert},
\end{equation}
where $\tau>0$ is the temperature.
For each position $i$, we treat the observed next item $v_{i+1}$ as the positive target and sample a set of
negative items $\mathcal{N}_i$ uniformly from $\mathcal{V}$. The sampled-softmax loss is
\begin{equation}
\label{eq:training-loss}
\mathcal{L}
=
-\frac{1}{|\mathcal{I}|}
\sum_{i\in\mathcal{I}}
\log
\frac{
\exp\bigl(s(\mathbf{h}_i,v_{i+1})\bigr)
}{
\exp\bigl(s(\mathbf{h}_i,v_{i+1})\bigr)
+
\sum_{v\in\mathcal{N}_i}
\exp\bigl(s(\mathbf{h}_i,v)\bigr)
},
\end{equation}
where $\mathcal{I}$ contains the valid prediction positions in a training batch.

Rather than initializing from pretrained weights, we optimize the embeddings, shared encoder parameters, and depth-specific adapters jointly from scratch under this objective.
At inference, candidate items are ranked by $s(\mathbf{h}_n,v)$.

\section{Experiments}
\label{sec:experiments}
We conduct experiments to answer the following research questions.
\textbf{RQ1:} What is the parameter--performance trade-off of sharing at a matched effective depth?
\textbf{RQ2:} Can depth-specific specialization improve the parameter--performance trade-off?
\textbf{RQ3:} How does performance change with computational depth for fixed shared blocks?
\textbf{RQ4:} How do loop strategies influence performance?

\subsection{Experimental Setup}
\label{sec:experimental-setup}
\noindent\textbf{Datasets.}
We evaluate \mymodel{} on four Amazon datasets~\cite{dataset}: ``Books'', ``Electronics'', ``Movies \& TV'' (Movies), and ``CDs \& Vinyl'' (CDs).
Following common preprocessing practices~\cite{sasrec,tiger}, we treat each review as a user--item interaction and order them chronologically for each user. We remove users and items with fewer than five interactions.
We adopt a leave-two-out split, reserving the last interaction of each sequence for testing and the second-to-last for validation, with the remaining interactions used for training.
Input histories are truncated to the 50 most recent interactions.
Table~\ref{tab:dataset-stats} summarizes the dataset statistics. \\
\begin{table}[t]
\centering
\caption{Statistics of the processed datasets. Interactions are rounded to millions (M). Density is reported as a percentage.}
\label{tab:dataset-stats}
\setlength{\tabcolsep}{3pt}
\resizebox{\columnwidth}{!}{%
\begin{tabular}{lccccc}
\toprule
Dataset & \# Users & \# Items & \# Interactions & Avg. length & Density \\
\midrule
Books & 694,897 & 686,623 & 10.05M & 14.47 & 0.002\% \\
Electronics & 226,753 & 143,316 & 2.01M & 8.86 & 0.006\% \\
Movies & 131,682 & 79,287 & 1.80M & 13.69 & 0.017\% \\
CDs & 91,737 & 131,154 & 1.34M & 14.57 & 0.011\% \\
\bottomrule
\end{tabular}}
\end{table}

\noindent\textbf{Evaluation Metrics.}
We report NDCG@10 (N@10) and HR@10 (H@10) under full-item ranking, excluding items in the input history.
To measure parameter efficiency, we count unique encoder parameters, including LoRA adapters but excluding item and input positional embeddings.
Parameter reductions are computed relative to the stacked baseline at the same effective depth. \\

\noindent\textbf{Implementation Details.}
Both backbones use 64-dimensional item embeddings and a dropout rate of 0.5.
HSTU uses eight attention heads, with query/key and value dimensions of 16 per head.
Mamba-2 uses a state size of 128, an expansion factor of 2, a head dimension of 64, and a convolution width of 4.
We evaluate recursive configurations with $K \in \{1,2,4\}$ at effective depths of 8, 16, and 24, with $R$ determined by $R=D_{\mathrm{eff}}/K$.
LoRA ranks are searched over $\{1,2,4,8,16\}$.
All models are trained from scratch using sampled softmax with 512 negatives and a temperature of 0.05.
We use Muon for two-dimensional non-embedding parameters and AdamW for the remaining parameters, with a learning rate of $10^{-3}$, no weight decay, and a batch size of 1,024.
Training runs for up to 500 epochs, with early stopping if validation N@10 does not improve for five consecutive epochs.
All experiments run on a single NVIDIA A100 (80\,GB) GPU with bfloat16 encoder computation.

\subsection{Parameter--Performance Trade-offs (RQ1)}
\label{sec:matched-depth}
We first compare stacked and recursive encoders at $D_{\mathrm{eff}}=16$ for both backbones.
Table~\ref{tab:main-results} reports the results for the sixteen-layer stacked baseline and \mymodel{} using $(K,R)=(1,16)$ and $(2,8)$. All recursive configurations use model-loop.
Each shared structure is evaluated as \mymodel{} (w/o LoRA), with strict parameter sharing, and \mymodel{} (w/ LoRA), with depth-specific specialization. \\

\begin{table*}[t]
\centering
\caption{
Matched-depth comparison at $D_{\mathrm{eff}}=16$ (model-loop). Params are encoder parameters in thousands. Superscripts on LoRA rows denote the per-dataset rank selected by validation N@10, which also determines H@10 and Params. \textbf{Bold} and \underline{underlined} denote the best and second-best results within each backbone panel, respectively. Avg.\ $\Delta$ (\%) is the per-dataset relative change with respect to the stacked baseline of the same backbone, averaged over the four datasets. Params $\downarrow$ (\%) is the encoder parameter reduction relative to the stacked baseline; ranges span the four datasets.}
\label{tab:main-results}
\setlength{\tabcolsep}{3pt}
\renewcommand{\arraystretch}{1.15}
\resizebox{\textwidth}{!}{%
\begin{tabular}{lc*{4}{ccc}>{\columncolor{blue!7}}c>{\columncolor{blue!7}}c>{\columncolor{orange!12}}c}
\toprule
 & & \multicolumn{3}{c}{Books} & \multicolumn{3}{c}{Electronics} & \multicolumn{3}{c}{Movies} & \multicolumn{3}{c}{CDs} & \multicolumn{2}{>{\columncolor{blue!7}}c}{Avg.\ $\Delta$ (\%)} & Params \\
\cmidrule(lr){3-5}\cmidrule(lr){6-8}\cmidrule(lr){9-11}\cmidrule(lr){12-14}\cmidrule(lr){15-16}\cmidrule(lr){17-17}
Method & $(K,R)$ & N@10 & H@10 & Params & N@10 & H@10 & Params & N@10 & H@10 & Params & N@10 & H@10 & Params & N@10 & H@10 & $\downarrow$ (\%) \\
\midrule
\multicolumn{17}{l}{\textbf{HSTU} ($D_{\mathrm{eff}}=16$)} \\
Stacked & $(16,1)$ & \underline{0.0339} & 0.0611 & 660.4 & \textbf{0.0243} & \textbf{0.0441} & 660.4 & \textbf{0.0519} & \textbf{0.0942} & 660.4 & \underline{0.0502} & \underline{0.0892} & 660.4 & -- & -- & -- \\
\mymodel{} (w/o LoRA) & $(1,16)$ & 0.0316 & 0.0575 & 41.3 & 0.0233 & 0.0418 & 41.3 & 0.0476 & 0.0864 & 41.3 & 0.0432 & 0.0776 & 41.3 & $-8.28$ & $-8.10$ & 93.8 \\
\mymodel{} (w/ LoRA) & $(1,16)$ & \textbf{0.0348}\textsuperscript{8} & \textbf{0.0626} & 139.6 & \underline{0.0234}\textsuperscript{16} & 0.0423 & 237.9 & 0.0483\textsuperscript{8} & 0.0871 & 139.6 & 0.0486\textsuperscript{16} & 0.0867 & 237.9 & $-2.79$ & $-2.99$ & 64.0--78.9 \\
\mymodel{} (w/o LoRA) & $(2,8)$ & 0.0319 & 0.0579 & 82.5 & 0.0233 & 0.0419 & 82.5 & \underline{0.0504} & 0.0908 & 82.5 & 0.0488 & 0.0872 & 82.5 & $-3.92$ & $-4.02$ & 87.5 \\
\mymodel{} (w/ LoRA) & $(2,8)$ & \underline{0.0339}\textsuperscript{16} & \underline{0.0612} & 279.2 & \underline{0.0234}\textsuperscript{1} & \underline{0.0424} & 94.8 & 0.0500\textsuperscript{4} & \underline{0.0909} & 131.7 & \textbf{0.0520}\textsuperscript{16} & \textbf{0.0921} & 279.2 & $-0.94$ & $-0.99$ & 57.7--85.6 \\
\midrule
\multicolumn{17}{l}{\textbf{Mamba-2} ($D_{\mathrm{eff}}=16$)} \\
Stacked & $(16,1)$ & 0.0237 & 0.0439 & 691.4 & \underline{0.0170} & \underline{0.0314} & 691.4 & 0.0332 & \underline{0.0627} & 691.4 & \underline{0.0282} & \underline{0.0527} & 691.4 & -- & -- & -- \\
\mymodel{} (w/o LoRA) & $(1,16)$ & 0.0239 & 0.0442 & 43.3 & 0.0166 & 0.0307 & 43.3 & 0.0322 & 0.0606 & 43.3 & 0.0257 & 0.0484 & 43.3 & $-3.35$ & $-3.26$ & 93.7 \\
\mymodel{} (w/ LoRA) & $(1,16)$ & \textbf{0.0252}\textsuperscript{2} & \textbf{0.0463} & 67.9 & \textbf{0.0171}\textsuperscript{8} & \textbf{0.0321} & 141.8 & \textbf{0.0336}\textsuperscript{4} & \underline{0.0627} & 92.5 & 0.0276\textsuperscript{8} & 0.0519 & 141.8 & $+1.50$ & $+1.54$ & 79.5--90.2 \\
\mymodel{} (w/o LoRA) & $(2,8)$ & 0.0239 & 0.0442 & 86.5 & 0.0163 & 0.0301 & 86.5 & 0.0319 & 0.0610 & 86.5 & 0.0263 & 0.0495 & 86.5 & $-3.48$ & $-3.06$ & 87.5 \\
\mymodel{} (w/ LoRA) & $(2,8)$ & \underline{0.0247}\textsuperscript{4} & \underline{0.0454} & 135.8 & 0.0169\textsuperscript{16} & 0.0313 & 283.6 & \underline{0.0334}\textsuperscript{2} & \textbf{0.0633} & 111.1 & \textbf{0.0287}\textsuperscript{8} & \textbf{0.0534} & 185.0 & $+1.50$ & $+1.35$ & 59.0--83.9 \\
\bottomrule
\end{tabular}}
\end{table*}

\noindent\textbf{Parameter savings under strict sharing.}
Without LoRA, two independent blocks looped eight times reduce encoder parameters by approximately 87.5\% for both backbones, with average relative losses of roughly 3--4\% in N@10 and H@10.
This indicates that much of the independent parameterization can be removed while retaining most of the performance at the same computational depth. Moreover, the extent of sharing that preserves performance varies across backbones. Reducing $K$ from two to one increases HSTU's average N@10 loss from 3.92\% to 8.28\%, whereas Mamba-2's loss remains near 3.4\%. Thus, retaining two independent blocks provides a more favorable trade-off for HSTU, while Mamba-2 supports more aggressive sharing with little additional average performance loss.
These results suggest that compact shared encoders can retain much of the performance of deeper independent stacks when the sharing degree is suited to the backbone.\\

\noindent\textbf{Performance recovery with depth-specific specialization.}
Adding LoRA to the same $(2,8)$ structure narrows HSTU's average N@10 loss from 3.92\% to 0.94\% and turns Mamba-2's 3.48\% loss into a 1.50\% gain.
These improvements retain encoder parameter reductions of at least 57.7\% and 59.0\%, respectively, across the four datasets.
The results suggest that part of the performance loss under strict sharing stems from restricting depth-specific transformations, rather than requiring fully independent blocks at every depth.
Low-rank specialization provides an efficient way to restore this flexibility while preserving substantial parameter savings. Its benefits nevertheless vary across datasets.
For HSTU on CDs, LoRA raises N@10 from 0.0488 to 0.0520, exceeding the stacked baseline of 0.0502, whereas on Movies it does not improve over the counterpart without LoRA.
Thus, depth-specific specialization improves the observed parameter--performance trade-off on average, while its benefits remain dependent on the backbone and dataset.\\

\begin{figure}[ht]
\centering
\includegraphics[width=0.9\columnwidth]{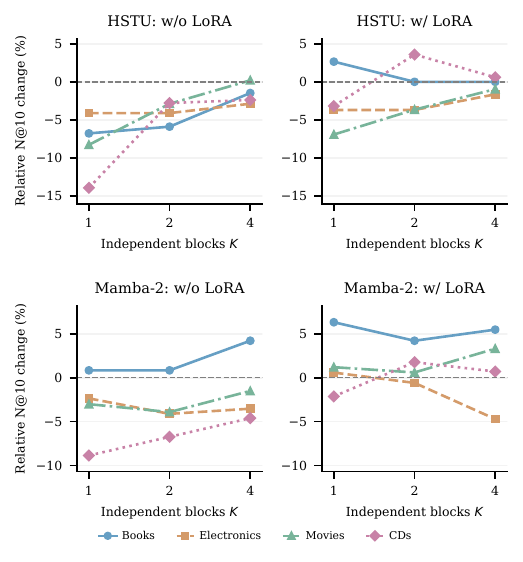}
\caption{Effect of independent block count at $D_{\mathrm{eff}}=16$ under model-loop, with $R=16/K$.
}
\label{fig:sharing}
\end{figure}

\noindent\textbf{Effect of independent block count.}
Figure~\ref{fig:sharing} extends the comparison to $K\in\{1,2,4\}$ while fixing the effective depth at 16.
For HSTU without LoRA, increasing $K$ from two to four narrows the average N@10 loss from 3.92\% to 1.64\%, while retaining a 75\% encoder parameter reduction. 
With LoRA, the corresponding loss decreases more modestly, from 0.94\% to 0.50\%. This smaller improvement suggests that with depth-specific specialization, fewer independent blocks already approach the stacked baseline, leaving less room for improvement from increasing $K$.
For Mamba-2, adapted encoders achieve average N@10 gains of 1.20--1.50\% over the stacked baseline across all three block counts, indicating that competitive performance is attainable even with a small shared base.
The dataset-level curves show that a larger $K$ does not consistently yield higher N@10, even at the same effective depth.
These observations suggest that the number of independent blocks should be treated as a capacity allocation choice rather than a quantity to maximize, highlighting the importance of balancing shared capacity and depth-specific specialization.

The results also reveal opportunities to allocate capacity more efficiently.
For Mamba-2, the adapted $(1,16)$ configuration achieves an average N@10 gain of 1.50\% over the stacked baseline, essentially matching the gain of the adapted $(2,8)$ configuration.
Its encoder parameter count is lower on every dataset, ranging from 67.9K to 141.8K, compared with 111.1K--283.6K for $(2,8)$. Thus, a smaller shared base can remain competitive when complemented by suitable depth-specific updates. This comparison illustrates why shared block count and adapter capacity should be considered jointly: allocating parameters to additional independent blocks is not the only way to obtain expressive recursive encoders.

\subsection{Effect of Depth-Specific Specialization (RQ2)}
\label{sec:specialization}
We examine depth-specific specialization through adapter rank and training dynamics.
The rank analysis fixes $(K,R)=(2,8)$ with model-loop, while the training curves examine the more compact $(1,16)$ configuration. Both experiments retain $D_{\mathrm{eff}}=16$.\\

\begin{figure}[htbp]
\centering
\includegraphics[width=\columnwidth]{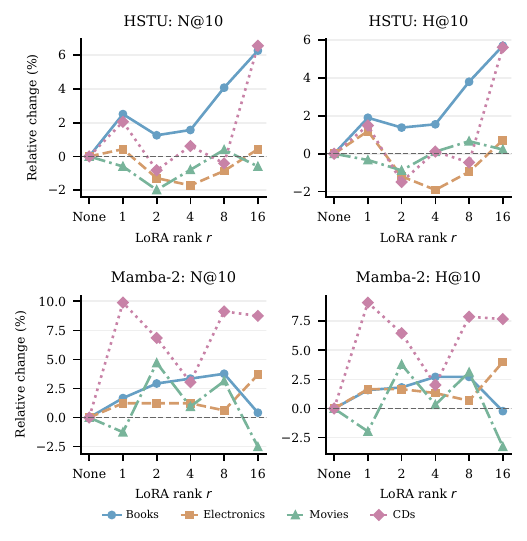}
\caption{Effect of adapter rank under model-loop with $(K,R)=(2,8)$.
Values are relative test performance changes from the counterpart w/o LoRA.
``None'' denotes no adapter.}
\label{fig:rank}
\end{figure}

\noindent\textbf{Effect of adapter rank.}
Figure~\ref{fig:rank} shows the relative performance changes from the corresponding encoder without LoRA.
For HSTU, rank 16 improves N@10 by 6.27\% on Books and 6.56\% on CDs.
For Mamba-2, rank 2 improves N@10 across all four datasets, with gains of 1.23--6.84\%.
These results demonstrate that depth-specific updates can effectively complement shared transformations, with even low-rank adapters providing useful specialization.
The rank yielding the largest gains varies across datasets and backbones.
For example, Mamba-2 on Movies benefits most from rank 2 in N@10, whereas Electronics attains its largest gain at rank 16. 
This variation highlights rank as a flexible means of allocating depth-specific capacity. Rather than requiring large adapters throughout, low-rank adapters can supply the specialization each setting needs.

The parameter cost of specialization further motivates selective rank allocation.
For HSTU with $(K,R)=(2,8)$, increasing the rank from 1 to 16 raises encoder parameters from 94.8K to 279.2K, while the shared structure remains unchanged. This additional capacity produces different gains across datasets, as illustrated by the rank curves. Rank therefore offers a controllable budget for depth-specific transformations, allowing the encoder to retain strong sharing while adjusting its specialization capacity. \\

\begin{figure}[thbp]
\centering
\includegraphics[width=\columnwidth]{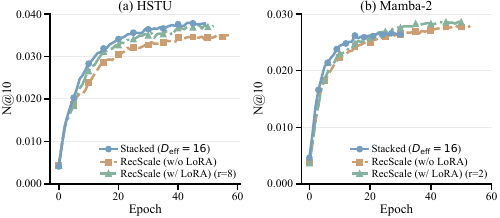}
\caption{Training dynamics on Books for the sixteen-layer stacked baseline and \mymodel{} with $(K,R)=(1,16)$, without and with LoRA ($r=8$ for HSTU; $r=2$ for Mamba-2).}
\Description{Line plot showing validation NDCG@10 across training epochs for HSTU and Mamba-2 models, comparing original, shared block, and LoRA-enhanced variants.}
\label{fig:training-curves}
\end{figure}

\noindent\textbf{Training dynamics.}
Figure~\ref{fig:training-curves} compares validation N@10 trajectories on Books for the sixteen-layer stacked baseline, \mymodel{} with $(K,R)=(1,16)$ without LoRA, and its adapted counterpart. HSTU uses rank 8 and Mamba-2 uses rank 2.
For HSTU, the adapted encoder approaches the stacked baseline more closely during later epochs than its counterpart without LoRA.
For Mamba-2, rank-2 specialization enables the single-block encoder to attain higher N@10 in later epochs than both comparison models.
These trajectories illustrate how shared weights and depth-specific adapters can be trained jointly from scratch to achieve competitive performance under aggressive sharing. Together, the rank analysis and training curves show that depth-specific specialization improves the performance of compact shared encoders while preserving their parameter efficiency.

\subsection{Recursive Computation: Depth and Order}
\label{sec:depth-order}
We examine how computational depth and loop strategy shape the performance of recursive encoders. \\

\begin{figure}[t]
\centering
\includegraphics[width=\columnwidth]{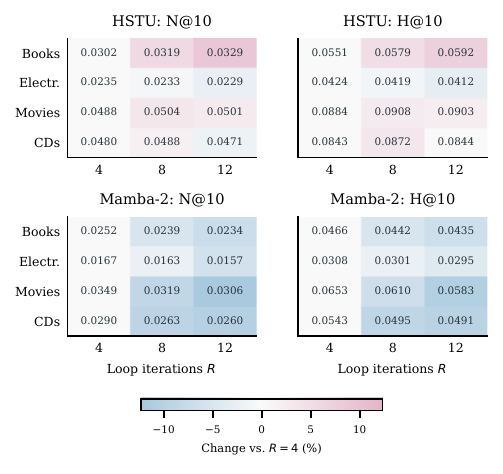}
\caption{Effect of loop iterations for \mymodel{} (w/o LoRA) with $K=2$ under model-loop. Colors indicate relative changes from $R=4$, using a shared scale across panels.}
\label{fig:iterations}
\end{figure}

\noindent\textbf{Effect of loop iterations (RQ3).}
We fix $K=2$ and vary $R\in\{4,8,12\}$ under model-loop without LoRA, yielding effective depths of 8, 16, and 24.
Figure~\ref{fig:iterations} shows that HSTU on Books improves N@10 from 0.0302 to 0.0329 as $R$ increases from four to twelve, a relative gain of 8.94\% without additional encoder parameters.
This demonstrates that repeated applications of shared transformations can improve recommendation performance within a fixed parameter budget. The preferred recurrence depth varies across datasets.
HSTU on Movies and CDs achieves its highest N@10 at $R=8$ among the evaluated settings, whereas Electronics favors $R=4$.
For Mamba-2, $R=4$ gives the highest scores across the four datasets in both metrics.
These patterns indicate that the value of additional computation depends on the shared transformations and the recommendation data.
Loop iterations therefore provide a way to adjust computational depth independently of parameter count, with the appropriate depth selected for each setting.\\

\noindent\textbf{Comparison across effective depths.}
Table~\ref{tab:depth-scaling} places these depth changes in context by comparing stacked encoders with \mymodel{} at effective depths of 8, 16, and 24.
At depth 24, adapted HSTU retains a mean encoder parameter reduction of 74.9\%, with an average relative N@10 loss of 0.93\% against its depth-matched stacked baseline.
Adapted Mamba-2 reduces parameters by 77.0\% while achieving a 1.45\% average N@10 gain.
These results extend the parameter-efficiency findings beyond depth 16, showing that a compact shared base with depth-specific specialization remains competitive across the evaluated depths.

The comparison also distinguishes efficient depth expansion from the benefits of depth itself. Increasing stacked depth from 8 to 24 triples the block parameter budget, while the mean N@10 index changes from 100 to 99.16 for HSTU and 94.26 for Mamba-2.
Thus, the evaluated deeper stacks do not establish a consistently stronger performance target.
For \mymodel{}, sharing keeps the base parameter count fixed as depth increases, while adapters allocate additional capacity to individual block applications.
This offers a more economical way to explore depth, without assuming that greater depth necessarily improves recommendation performance.

Relative savings and absolute model size provide complementary views of depth scaling.
For adapted HSTU, the mean encoder parameter count increases from 134.8K at depth 8 to 248.4K at depth 24, while the reduction relative to the depth-matched stacked baseline grows from 59.2\% to 74.9\%.
The shared base remains fixed, and additional parameters are allocated to depth-specific adapters rather than independent blocks.
Consequently, deeper adapted encoders remain parameter-efficient without a fixed parameter budget. \\

\begin{figure}[t]
\centering
\includegraphics[width=\columnwidth]{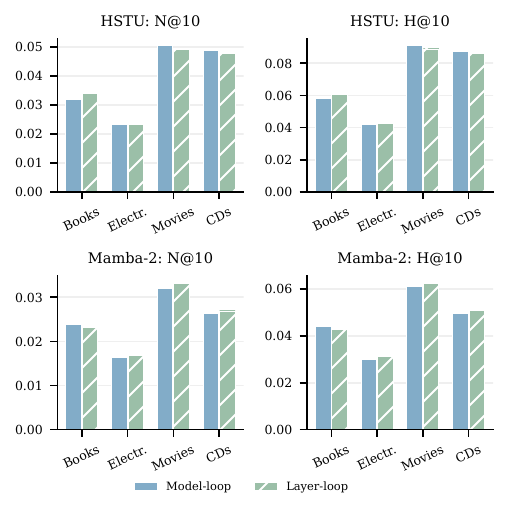}
\caption{Comparison of model-loop and layer-loop with $(K,R)=(2,8)$ and without LoRA.
Both strategies use the same encoder parameter count and effective depth.}
\label{fig:order}
\end{figure}

\begin{table}[t]
\centering
\caption{Cross-depth comparison on four Amazon datasets. N@10 and H@10 are normalized to each dataset's
eight-layer stacked baseline (100), then averaged
across datasets. Params denotes mean encoder parameters in thousands. Params $\downarrow$ (\%) is the mean encoder parameter reduction relative to the depth-matched stacked baseline. \mymodel{} uses $K=2$ and model-loop, with LoRA ranks selected by validation N@10.}
\label{tab:depth-scaling}
\setlength{\tabcolsep}{3pt}
\renewcommand{\arraystretch}{1.15}
\resizebox{\columnwidth}{!}{%
\begin{tabular}{clccc>{\columncolor{orange!12}}c}
\toprule
$D_{\mathrm{eff}}$ & Method & N@10 & H@10 & Params & Params $\downarrow$ (\%) \\
\midrule
\multicolumn{6}{l}{\textbf{HSTU}} \\
8 & Stacked & 100.00 & 100.00 & 330.2 & 0.0\% \\
8 & \mymodel{} (w/o LoRA) & 93.68 & 93.61 & 82.5 & 75.0\% \\
8 & \mymodel{} (w/ LoRA) & 98.47 & 98.25 & 134.8 & 59.2\% \\
\addlinespace[2pt]
16 & Stacked & 99.82 & 99.94 & 660.4 & 0.0\% \\
16 & \mymodel{} (w/o LoRA) & 95.90 & 95.92 & 82.5 & 87.5\% \\
16 & \mymodel{} (w/ LoRA) & 98.88 & 98.94 & 196.2 & 70.3\% \\
\addlinespace[2pt]
24 & Stacked & 99.16 & 99.23 & 990.6 & 0.0\% \\
24 & \mymodel{} (w/o LoRA) & 95.24 & 95.14 & 82.5 & 91.7\% \\
24 & \mymodel{} (w/ LoRA) & 98.23 & 97.83 & 248.4 & 74.9\% \\
\midrule
\multicolumn{6}{l}{\textbf{Mamba-2}} \\
8 & Stacked & 100.00 & 100.00 & 345.7 & 0.0\% \\
8 & \mymodel{} (w/o LoRA) & 99.93 & 99.99 & 86.5 & 75.0\% \\
8 & \mymodel{} (w/ LoRA) & 102.77 & 102.15 & 125.0 & 63.8\% \\
\addlinespace[2pt]
16 & Stacked & 96.93 & 97.22 & 691.4 & 0.0\% \\
16 & \mymodel{} (w/o LoRA) & 93.58 & 94.26 & 86.5 & 87.5\% \\
16 & \mymodel{} (w/ LoRA) & 98.40 & 98.54 & 178.9 & 74.1\% \\
\addlinespace[2pt]
24 & Stacked & 94.26 & 95.02 & 1037.0 & 0.0\% \\
24 & \mymodel{} (w/o LoRA) & 91.02 & 92.21 & 86.5 & 91.7\% \\
24 & \mymodel{} (w/ LoRA) & 95.55 & 95.81 & 238.9 & 77.0\% \\
\bottomrule
\end{tabular}}
\end{table}

\noindent\textbf{Effect of loop strategies (RQ4).}
We compare model-loop and layer-loop with $(K,R)=(2,8)$ and without LoRA for both backbones, holding parameter count and effective depth fixed.
As shown in Figure~\ref{fig:order}, layer-loop improves HSTU's N@10 on Books by 6.27\% over model-loop.
For Mamba-2 on Movies, it improves N@10 by 3.76\% and H@10 by 2.13\%.
These gains show that the composition order of shared transformations can meaningfully influence performance without adding parameters or block applications.
The preferred strategy remains specific to the setting. HSTU favors model-loop on Movies and CDs, while Mamba-2 favors model-loop on Books and layer-loop on the other three datasets.
Loop order therefore provides an additional degree of flexibility for configuring recursive encoders.
Together, these analyses show that computational depth and loop strategy complement parameter allocation, allowing repeated computation to fit the backbone and dataset.

\section{Conclusion}
We revisited depth scaling in sequential recommendation by separating computational depth from independent parameterization. We presented \mymodel{}, which combines recursive parameter sharing with depth-specific low-rank specialization for HSTU and Mamba-2 encoders trained from scratch.
Experiments on four Amazon datasets show that shared computation can replace a substantial proportion of independent layers while retaining competitive performance.
Depth-specific specialization further improves this trade-off, recovering performance with limited additional parameters.
Our analyses highlight the importance of jointly considering shared capacity, specialization, computational depth, and loop order.
These findings support stacking less and looping more as a parameter-efficient alternative to independent depth expansion.

\bibliographystyle{ACM-Reference-Format}
\bibliography{references}

\end{document}